%% file: arxiv_preprint/arxiv.tex
\documentclass[sigconf]{IEEEtran}
\input{tex/macros}

\AtBeginDocument{%
  }

\usepackage{cleveref}
\usepackage{verbatim}
\usepackage{tikz}
\newcommand*\circled[1]{\tikz[baseline=(char.base)]{
    \node[shape=circle,draw,inner sep=0.5pt] (char) {#1};}}
\usepackage{xurl}
\usepackage{hyperref}
    
\makeatletter
\let\old@ps@headings\ps@headings
\let\old@ps@IEEEtitlepagestyle\ps@IEEEtitlepagestyle
\def\psccfooter#1{%
    \def\ps@headings{%
        \old@ps@headings%
        \def\@oddfoot{\strut\hfill#1\hfill\strut}%
        \def\@evenfoot{\strut\hfill#1\hfill\strut}%
    }%
    \def\ps@IEEEtitlepagestyle{%
        \old@ps@IEEEtitlepagestyle%
        \def\@oddfoot{\strut\hfill#1\hfill\strut}%
        \def\@evenfoot{\strut\hfill#1\hfill\strut}%
    }%
    \ps@headings%
}
\makeatother

\begin{document}


\title{Bridging the Data and Model Granularity Gap Utilizing Optimization and Hybrid Co-Simulation}



\author{
\IEEEauthorblockN{Alexander Kocher, Luc Janecke, Arjun Kumar Madhusoodhanan, Julian Hoffmann\\Hüseyin K. Çakmak, Veit Hagenmeyer\\ Karlsruhe Institute of Technology (KIT), Institute for Automation and Applied Informatics, Karlsruhe, Germany}
}
\maketitle

\begin{abstract}

Power grid simulations are essential for analyzing the capabilities of the existing grid and future infrastructure, such as in the context of expanding renewable energies or assessing flexibility in coupled energy systems.
Unfortunately, collaboration in energy systems is hindered by the model and data granularity gap, and is further impeded by the various simulation software used and their formats. 
The present paper introduces an optimization and hybrid co-simulation-based solution to the granularity gap problem, drawing upon a case study that involves temporal and spatial dimensions of power demand data and accounts for the coupling of local energy systems with a high-voltage electrical grid, each using different data, models, and software at various resolutions, formats, and origins.  By validating the simulation results with data from distribution network operators, we were able to demonstrate a good approximation, in particular using hybrid co-simulation of local multi-energy system models and optimization-based disaggregated time series.

\end{abstract}


\maketitle

\section{Introduction}
\label{sec:Introduction}
The granularity gap in large-scale energy systems is a growing challenge \cite{granularity_gap_Cao}, particularly in the context of decarbonization and the increased integration of renewable energy sources at lower voltage levels.
One of the main reasons for this is the differences in the spatial and temporal scale of investigation via data and models related to high-voltage (HV) and low-voltage (LV) grids.
The medium-voltage (MV) grid, serving as the aggregation and bonding layer between the LV and HV grids, must ensure a secure supply, as it connects mainly to industrial consumers and large-scale renewable energy sources.
Consequently, Germany plans to make its highest investments in MV installations to create a secure backbone of the power supply. According to the NAP 2024\footnote{"Netzausbauplan": Grid expansion plan of German DSOs} of 82 distribution grid operators (DSO) in Germany \cite{SMARD2025},  investments of 207 billion euros with a 50\% share for the MV grid and its connection to the LV and HV grids are needed until 2045. 
However, since the MV network has the least potential for innovation compared to the LV and HV grid, the medium voltage level is not the primary focus of this study. Instead, the 110~kV HV grid, serving as the interface to the transmission grid, is the weak network layer that requires special consideration due to the susceptibility to network overloads \cite{BNetzA2023}.
The LV grid, on the other hand, is of special interest since the energy transition is taking place here, which requires digitalization investments but bears high flexibility potentials.
The spatial resolution of the data is inherently different due to the various physical scales on which the respective grids operate.
On the other hand, the temporal resolution depends on the use case and can vary even for the same spatial resolution.
As a first step to bridge this gap, the coupling points between the LV and HV grid through the MV grid need to be clearly defined. As mentioned before, the MV grid acts for load and generation aggregation and the transport layer between the LV and HV grid. For the analysis of the granularity gap problem, all loads and generations connected to the MV grid are considered at the highest detail resolution and located in the LV grid. Thus, in the following, we assume a direct mapping between the LV and HV grid, with coupling points being the substations at the 110~kV grid. 
This is not an easy task, as even if either LV or HV grid models exist, their coupling points, i.e., substations, are often not public knowledge.
Thus, as a first step, an explicit assignment of LV grids, which represent municipalities, to substations of the HV grid is needed.
Although no similar approach is available in the literature, the next chapter will provide examples of top-down and bottom-up approaches for load estimation and mapping with temporal and spatial dimensions in the energy domain.

\subsection{Related Work}
Lyu et al. \cite{substation_assignment} solve the substation assignment problem by utilizing spatial power distribution data in conjunction with temporal user consumption data as inputs.
The goal is to assign the substations on a large scale to avoid over-supplied or under-supplied substations.
Unfortunately, the direct connection to the underlying grids after the assignment is not examined to close the granularity gap.
Additionally, the data used is collected in a specific region and contains sensitive user data.
As the method is not based on publicly available data, it is limited in transferability and not suitable as a general method for interchangeable regions.

The study in \cite{en10030361} addresses the challenges posed by the increasing integration of variable renewable energy sources (VRES), such as wind and solar, which are weather-dependent and only partially predictable.
The authors present a spatially-resolved electrical load model at the municipal level in Germany, providing detailed quarter-hourly load data to improve long-term energy forecasts and identify local overload risks, especially in municipalities with energy-intensive industries.
The methodology uses publicly available data and applies to other countries as well.
They focus solely on load data generation, without considering load-to-substation mapping.

In the context of regional self-supply, the authors \cite{KUHNBACH2021100609} analyze the regional balancing of electricity supply and demand in Germany for the year 2030, focusing on demand, supply, and demand-side flexibility across NUTS-3 regions.
They model hourly electricity demand and supply, cluster regions based on demand-supply fit, and assess the effectiveness of demand response, finding that demand response is more effective in urban and medium-sized city regions than in windy or heavily industrialized areas.

Top-down and Bottom-Up approaches are also utilized to couple models of different domains, as \cite{PISCIELLA2023129320} introduces a coordination algorithm to efficiently link bottom-up energy system models with top-down macroeconomic models, addressing the complex interactions between energy supply, demand, and the broader economy. 
By leveraging duality theory, the algorithm predicts bottom-up solutions, reducing computational demands and enabling faster convergence in integrated energy-economy modeling frameworks essential for policy and investment analysis.

The study in \cite{bs2019_210424} compares two urban energy simulation approaches: TRNSYS, a detailed bottom-up building simulation software, and the CEA toolbox, a simplified top-down GIS-based tool.
Using five non-residential buildings in Weimar, Germany, the study validates both models with actual energy consumption data to assess whether statistical, top-down simulations can accurately predict energy-efficient urban scenarios.

In general, top-down approaches are mainly data-oriented, whereas bottom-up approaches are simulation-based.

\subsection{Novel Approach and Contribution}
To the best of the authors' knowledge, there is no study on the integration of top-down and bottom-up approaches in a hybrid power grid co-simulation that also provides an evaluation of both approaches using reference data from grid operators.

As a contribution to addressing this research gap, we propose an open-data-based optimization method to solve the substation assignment problem using a hybrid co-simulation approach, thereby bridging the granularity gap between HV and LV grids.

\begin{figure*}[htbp!]
    \centering
    \includegraphics[width=0.95\textwidth]{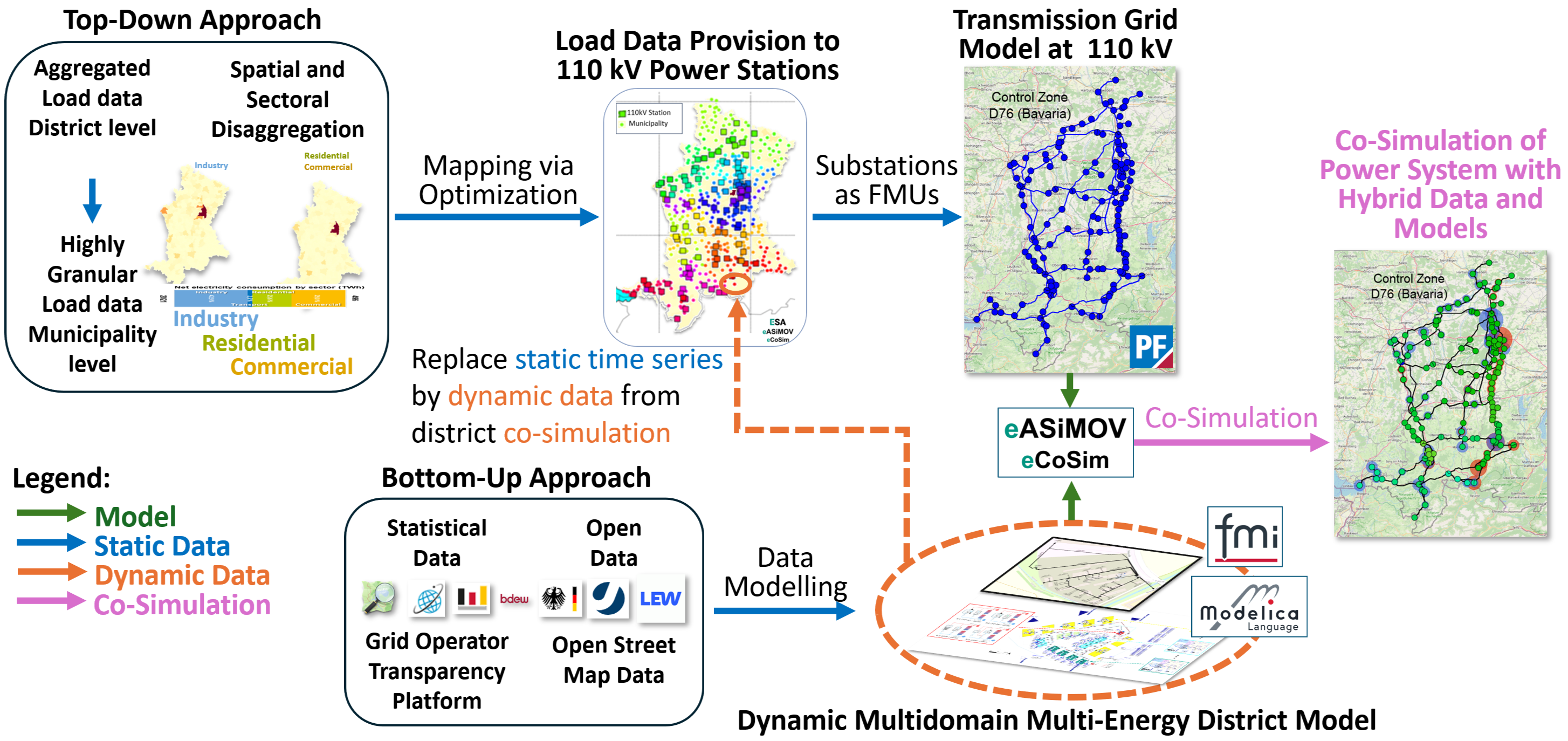}
    \caption{The methodology for solving the granularity gap with a novel concept using hybrid co-simulation. Static electrical load time series obtained from a top-down approach that is sectorally and spatially disaggregated from the district level are mapped via a multi-objective optimization to municipalities and re-aggregated at 110~kV substations. Within a co-simulation, a high-voltage (HV) grid model is fed by these static load time series and dynamic data from local multi-energy systems (MES) \cite{ChengBuccolieroKocher2025} for any \textit{region of interest} (RoI). The co-simulation framework eASiMOV-eCoSim enables the coupling of data and models with different temporal and spatial granularities, arbitrary software, and technology.}
    \label{fig:estimation_concept}
\end{figure*}

Our novel methodology, illustrated in \Cref{fig:estimation_concept}, is demonstrated through an example of a co-simulation of local energy systems and an HV grid at 110~kV level in the Swabia-Bavaria region of Germany, whose electrical demand data is provided by combining top-down and bottom-up approaches. 
The co-simulation enables the coupling of various models and simulations, which run with an arbitrary time resolution and are orchestrated for synchronized execution.

For the \textit{top-down approach}, the introduced optimization method adapts temporal and spatial data resolutions to solve the data and model granularity gap.
For this purpose, we utilize existing aggregated power demand data from another research context, which does not align with the current model's complexity and level of detail.
Thus, the aggregated electrical demand data at 110~kV needs to be disaggregated, considering the three main electricity-consuming sectors---residential, commercial, and industrial---and then assigned from districts to smaller administrative units, such as municipalities.
With the novel multi-objective optimization based on even substation utilization and Euclidean distance, the data is re-aggregated and assigned to the 110~kV substations in the target area.
Each substation in the HV grid is represented as a \textit{functional mockup unit} (FMU) for coupling the HV grid model to the co-simulation.
The FMUs, representing the substations and containing the re-aggregated electrical loads from the assigned municipalities, are coupled with the HV grid model in PowerFactory\footnote{https://www.digsilent.de} inside the co-simulation framework eASiMOV-eCoSim \cite{kocher2024}. 

For the contribution of the \textit{bottom-up approach}, a highly detailed analysis of local energy systems for any \textit{region of interest} (RoI), e.g., at municipality level, can be incorporated using multi-physics and multi-energy co-simulations that comprise building models with appliances and occupancy behavior together with heat and low-voltage grid models \cite{ChengBuccolieroKocher2025}.
The dynamically generated municipality co-simulation results are built upon a bottom-up approach. They can replace the static time series of electrical demand data of the top-down approach for any RoI, such as the municipalities.
Intermixing static load time series with local Multi-Energy System (MES) co-simulations, which are built from dynamic models, adds more flexibility to energy systems analyses, resulting in a \textit{hybrid modeling and analysis} approach. 

The remainder of this paper is organized as follows: \Cref{sec:Methodology} introduces the methodology for data modeling and its disaggregation with a multi-objective optimization towards the generation of simulation modules for a co-simulation, which is described in \Cref{sec:Model and Simulation Coupling} with a focus on hybrid co-simulation. A case study is presented in \Cref{sec:CaseStudy} and the results are evaluated and discussed in \Cref{sec:Evaluation}. The paper concludes with an outlook in \Cref{sec:Conclusion and Outlook}.

\section{Methodology}
\label{sec:Methodology}
This section shows how the region data is disaggregated and then assigned to the substations inside a network to represent the electrical loads.
The results are further transformed to make them more accessible for use within co-simulation environments. 

\subsection{Data Modeling}
\label{subsec:data modeling}
We study two approaches for load data provision, namely a \textit{top-down} and a \textit{bottom-up} approach, which are explained further in detail.

\subsubsection{Case-1: Data Disaggregation for Top-Down Approach}
As a basis for the disaggregation, the target area is analyzed in detail, including electricity consumption and statistical data such as population numbers and industrial structure.
For the electricity consumption, the shares by the residential, commercial, and industrial sectors are taken into account.
This data is then further transformed depending on the required spatial and temporal resolution for the target area.
The details are presented in \Cref{subsec:Disaggregation}.

\subsubsection{Case-2: Data Aggregation for Bottom-Up Approach}
\label{subsubsec: bottom-up approach}
As a second case, we examine a bottom-up approach utilizing multi-physical building and grid models in combination with open and statistical data at the municipal level.
The local electricity network and load estimations for a municipality are generated using our method presented in \cite{WeberJaneckeCakmak2024_1000171232}.
For each residential building, there are two options for representation.
The first approach is to utilize a detailed, multi-physical model that calculates the electrical load based on the current input values \cite{Cheng_variants}.
In the second option, the electricity consumption of the building is estimated using statistical data considering standard load profiles \cite{BEDW_Lastprofile2025} at the municipal level.
This second option is used in this study to estimate the electrical loads of non-residential and non-industrial buildings.
Industrial loads are calculated based on the size of the industrial area, if present, within a municipality.
Additionally, we assume a constant electricity consumption throughout the period.
Thus, the total electricity consumption in the area is calculated by combining the multi-physical residential buildings and estimated residential buildings, with the sum of the load estimations for industry and other non-residential buildings. 

\subsection{Multi-Objective Optimization for Disaggregation}
\label{subsec:Disaggregation}
After load time series are obtained for each municipality via the previously described disaggregation, they have to be assigned to at least one of the load-supplying substations in the area.
Since loads are clearly connected in a way that minimizes the cable path to the substation for cost reduction, and due to our assumption that different substations are loaded as evenly as possible during operation, a multi-objective optimization approach is chosen for this assignment problem.
Evidently, this assignment must satisfy the real-world capacity constraints of the substations' transformers, as outlined in the formal problem definition presented below.
To achieve a reasonable assignment, a \textit{hierarchical multi-objective optimization} approach is chosen, with the primary objective being distance and the secondary objective being balance.
That is to say, minimizing the distance of the load to the substation and minimizing the relative difference between the most loaded and least loaded substation during peak hours.
While an even relative loading of the substations is desirable, differences will inevitably occur in any power system.
At the same time, no station will supply a load on the other side of the supply area with several substations in between. 

For the definition of the first stage of the optimization problem, let as a nomenclature:
\begin{itemize}
  \item $i \in \{1, \dots, M\}$ denote the index of the municipalities defined as demand centers,
  \item $j \in \{1, \dots, S\}$ denote the index of the substations,
  \item $x_{ij} \in \{0, 1\}$ be a continuous variable indicating whether municipality $i$ is assigned to substation $j$ and by  which share,
  \item $d_{ij}$ be the Euclidean distance between municipality $i$ and substation $j$,
  \item $p_i$ be the peak load of municipality $i$,
  \item $C_j$ be the capacity of substation $j$.
\end{itemize}

The \textbf{primary objective} is defined as follows
\begin{equation}
\min \sum_{i=1}^M \sum_{j=1}^S d_{ij} \cdot x_{ij}
\end{equation}
subject to:\\
- each municipality is assigned to at least one substation:
\begin{equation}
\sum_{j=1}^S x_{ij} = {[0,1]}, \forall i = 1, \dots, M 
\end{equation}
- each substation serves at least one municipality:
\begin{equation}
\sum_{i=1}^M x_{ij} \geq 1, \forall j = 1, \dots, S 
\end{equation}
- and considering the capacity constraint:
\begin{equation}
\sum_{i=1}^M p_i \cdot x_{ij} \leq C_j, \forall j = 1, \dots, S \quad  x_{ij} \in \{0, 1\}, \forall i, j
\end{equation}\\
While this formulation uses the Euclidean distance, the metric can be replaced by any other representation of distance.
Namely, the closest path to the substation on the street network is of great interest, since cable is usually laid next to or under public ways.
The problem formulation would stay the same. 
The constraints ensure that each municipality is assigned to at least one substation, each substation serves at least one municipality, and no substation is overloaded during peak hours.

For the second stage of the optimization problem, we define the \textbf{secondary objective} for the balanced utilization of the substations. Define the utilization of substation $j$ as:
\begin{equation}
u_j = \frac{1}{C_j} \sum_{i=1}^M p_i \cdot x_{ij}
\end{equation}

With the substation utilization differences
\begin{equation}
\label{eq:delta_util}
\Delta\_util = \max_j u_j - \min_j u_j
\end{equation}
the \textbf{secondary objective} with lower priority is defined as:
\begin{equation}
\label{eq:sec_objective}
\min \Delta\_util
\end{equation}

For the secondary objective, utilization is defined by the current peak-time loading divided by the total capacity of the substation in question. Consequently, $\max_j u_j$ in (\ref{eq:delta_util}) denotes the overall maximum loading of any substation, and similarly $\min_j u_j$ in (\ref{eq:delta_util}) the minimum loading. Next, we define and minimize \(\Delta\_util\) in (\ref{eq:sec_objective}) so that over the entire supply area, the load is as evenly distributed as possible, while not worsening the solution of the first objective.

The result of this optimization is an assignment of municipalities to substations. The respective load of a municipality, or its share if multiple substations supply it, is added to the substation's loading in the desired temporal resolution. The result is saved in a \texttt{.csv} file containing the timeseries data of the load assignment at each substation in the chosen area.

\subsection{Building Functional Mockup Units}

With the proper assignment of the loads to their respective substations within a \texttt{.csv} file, the optimization result is transformed into a functional mockup unit (FMU) \footnote{https://fmi-standard.org/} for use in a co-simulation environment. This process is automated by using Dymola \cite{Dymola3ds2024} and its Python programming interface. 
Inside Dymola, a base model is built containing a Dymola \texttt{combiTimetable} connected to a \texttt{RealOutput}. The following process is automated by using the Python interface in Dymola. For each substation inside the \texttt{.csv} file, an individual Modelica model is created by using the base model and setting the content inside the \texttt{combiTimeTable} to the corresponding substation column from the \texttt{.csv} file. The resulting new \texttt{.mo} file is renamed according to the substation's identifier, saved, and immediately translated to an FMU. 

\section{Co-Simulation Model Coupling}
\label{sec:Model and Simulation Coupling}
This section introduces the used co-simulation framework eASiMOV-eCoSim \cite{kocher2024}. Furthermore, the model coupling capabilities between FMUs resulting from the previous section and middle to high-voltage power grid networks modeled in PowerFactory are shown. The concept of the hybrid simulation is explained in the last subsection.

\subsection{eCoSim Co-Simulator}
\label{subsec:ecosim}
The co-simulation framework eASiMOV-eCoSim \cite{Cakmak2019}, shortly referred to as eCoSim, is used as the orchestrator for the co-simulation in this paper. 
It enables model coupling from different technologies such as general Python code, FMUs, or Matlab-based models \cite{dai_ensuring_2024}. At its core, it operates on a client-server architecture, with the main orchestrator acting as the server that connects the data flow of different clients. 
The clients are referred to as simulation modules and represent simulation models that participate in a co-simulation.
The different types of modules, i.e., Python-based, FMU, or Matlab, can be intermixed in a single co-simulation.
It is also possible to couple different co-simulations with each other by using the concept of a sub-simulation. 
In this concept, one of the co-simulations is designated as the main simulation and connects with the sub-simulation through a dedicated coupling module on the sub-simulation's side.
With the help of this simulation module, the main simulation is synchronized with its sub-simulation.

\subsection{Co-Simulation Model Setup}
\label{subsec:Model Setup}
PowerFactory is a commercial software package for simulation and analysis of electrical power systems from DIgSILENT\footnote{https://www.digsilent.de}. Its restriction to the Windows operating system and the need for an active license during the runtime of either the program itself or the usage of the Python API make the coupling with other programs challenging.  
To couple PowerFactory inside a co-simulation, the Pyro\footnote{https://pyro5.readthedocs.io} framework is used. Pyro allows building applications where so-called Pyro objects can be accessed over a network. This allows an execution on a single local machine or for a distributed approach, which eCoSim supports. 
To enable this coupling, a new kind of simulation module is introduced in eCoSim. On the target machine running PowerFactory (either locally or remotely), a Python script is created that runs a Pyro server. This Pyro server serves as an interaction point for the eCoSim server to access a Pyro object, which uses the PowerFactory API to access the grid model in PowerFactory. Within the script, the necessary methods for the simulation are annotated with the Pyro "@expose" decorator, allowing the server to call and execute them. Necessary methods for the model coupling are \textit{initialization()}, \textit{do\_step()}, and \textit{finish()} during the simulation runtime. Other functionalities, such as data pre- or post-processing, can be written into the Pyro server file and do not require the "@expose" decorator, and therefore cannot be accessed by the eCoSim server. With this, intellectual property that should not be shared with the simulation server is kept hidden.

\subsection{Hybrid Simulation Configuration}
To enable a hybrid simulation that combines top-down and bottom-up approaches, a new sub-simulation is required to represent the lower spatial resolution area. The coupling point for this new sub-simulation is the simulation module of the substation, where all or some of the municipalities it supplies are exchanged with local MES models according to the previously described bottom-up approach \Cref{subsec:data modeling}. The remaining modules and the overall configuration for the main simulation remain unchanged. 
For the implementation of the sub-simulation, the same workflow as explained in the two preceding subsections can be used. The only difference is an additional simulation module that transfers the data from the sub-simulation to the main-simulation using the Pyro interface. 

\section{Case Study: Swabian Bavaria Region - Germany}
\label{sec:CaseStudy}
This section introduces the case study region and the data sources. The goal for the temporal resolution for our method is hourly, while the spatial resolution is at district level. Furthermore, the optimization procedure for mapping municipalities to substations is illustrated.

\subsection{110kV High Voltage Model}
The study focuses on the Swabian Bavaria region in southwestern Bavaria, Germany. This area comprises 17 districts which correspond to the Nomenclature of Territorial Units for Statistics level 3 (NUTS 3) and includes 435 municipalities corresponding to the lower Local Administrative Unit (LAU) level.
A non-generic electrical model, developed using publicly available data, represents the 110~kV distribution grid in the D76 control zone, comprising 149 substations, 300 transformers, and 140 synchronous machines. Of these substations, 113 supply municipal loads, while 36 are connected to hydropower plants and excluded from the optimization procedure.
The model is implemented in DIgSILENT PowerFactory and employed for static power flow analysis and quasi-dynamic simulations to capture the operational behavior of the regional grid under varying load and generation conditions.

\subsection{Low Voltage Model - Rögling}
For the hybrid simulation, the municipality of Rögling (see \circled{R} in \Cref{fig:lechwerke_optimization_results}) is chosen as the RoI because of its compact size and simple municipal boundaries.
It is located in the northern part of the region and has approximately 600 inhabitants.

During the local electrical network generation, as explained in \Cref{subsubsec: bottom-up approach}, 444 houses are identified, with 239 classified as residential buildings.
The load estimations for these residential buildings are exchanged with detailed multi-physical house models ranging from single-family detached to non-detached houses. 
These include models and control of various household facilities, such as heat pumps, ventilation, thermal regulation, and occupancy profiles that describe human behavior \cite{CakmakKocherCheng_video}.

\subsection{Datasets for Top Down Approach}
Potential data sources for this region require the Final Electricity Consumption (FEC) across end-use sectors, including industry, transport, agriculture, households, and commerce, in the form of a time series at either the NUTS 3 national level or the LAU level.

The optimization model ETHOS.NESTOR \cite{Kullmann_ethos}\cite{Lopion_ethos} delivers a dataset that contains the FEC as a time series in an hourly temporal resolution for a whole year. These are based on a scenario analysis for the prediction of the energy mix for the year 2025 \cite{Ethos_online_bericht}.
The spatial resolution is on the NUTS 3 level, containing the 17 districts in the region. These need to be further disaggregated to the LAU level, consisting of 435 municipalities. 

An open data source is provided on the website by the Bavarian government \cite{bayrisch_energie_atlas} called the Bavarian Energy Atlas (BEA). 
On a map overview, data on different types of energy sources, such as photovoltaics, wind power, or FEC, can be viewed and extracted.
For this study, we focus only on the FEC data.
These have a configurable spatial resolution ranging from entire regions in Bavaria to the LAU level.
Since the temporal resolution is only available aggregated to the annual FEC, disaggregation into hourly electrical demand data is necessary for our case with this dataset.
The underlying data \cite{LfStat_2025} is from the Bavarian State Office for Statistics for the year 2023.
For this case study, we used the ETHOS.NESTOR dataset \cite{Kullmann_ethos} for the trajectory of the time series while using the FEC data from the BEA to obtain the absolute values per time step.
To achieve this, the energy time series for the 17 districts are normalized so that they can then be scaled to the respective FEC at the NUTS 3 level.
For the evaluation, the top-down approach was also applied using only the ETHOS.NESTOR dataset by directly obtaining the FEC from the time series, but the resulting optimization-based mapping delivered worse results than with the aforementioned mix of datasets.
Due to space limitations, this paper presents only the evaluation for the mixed dataset that will be referred to as \textit{scaled time series}.
Other datasets, including open data, can also be used to generate time series data or provide the FEC.

\subsection{Data Disaggregation and Preprocessing}
The introduced approach yields a time series for each district. However, for the purpose of this analysis, a lower spatial resolution is needed, and therefore, the data is disaggregated from district to municipality level.
In order to achieve that, the scaled time series is separated into two parts: industrial, as well as residential and commercial power demand.
Since the industrial electrical energy consumption is obtained from \cite{Genesis_regional} as a yearly energy consumption value on the district level, it needs to be converted to an hourly power time series first.
Because industrial companies typically operate in shifts and ideally produce 24/7, with the majority of electrical energy consumption dedicated to production, we assume a constant load throughout the year.
That simplifies the time series calculation to simply dividing the yearly industrial energy value by 8,760 hours per year.

In a further step, this time series can be piecewise subtracted from the scaled total time series to obtain the two desired individual parts.
To disaggregate these two time series from the district to the municipal level, the inhabitants and industrial land-use data per municipality are used as a share of the respective values for the entire district.
The former is used for residential and commercial demand, while the latter is concerned with industrial demand.
While in theory the remainder after subtracting the industrial load encompasses more than just the residential and commercial sectors, we assume that their consumption is either highly correlated with the number of inhabitants or their share of consumption is very small and therefore negligible. 

As for the actual disaggregation, for each municipality, each time step of the two district time series is multiplied with the respective municipal share of land-use and inhabitants and then added together to result in a single value per time step. This forms the municipal time series.

The industrial land-use is queried from OpenStreetMaps' (OSM) \cite{OSM} Overpass API using the tag \textit{"landuse=industrial"} and allocated to a corresponding district and municipality if more than 50\% of the tagged area is inside it.
The inhabitant data, as well as the population centers used as the actual geographical positions of electrical demand in the optimization, are sourced from the Federal Agency for Cartography and Geodesy \cite{cartography}.

The next step is to compute the peak load as the maximum electrical demand of all time steps of each municipality so that the optimization can account for simultaneous loads.

The last step in preprocessing is to load the transformer ratings for use in capacity constraints and substation positions, which, together with the population center, are used to compute a distance matrix of demand centers to supply nodes. 
After completing the steps above, the optimization method described in \cref{subsec:Disaggregation} is used to aggregate the electrical demand at the substations. 

\section{Evaluation}
\label{sec:Evaluation}

In this chapter, the applicability of the methodology is demonstrated for the case study region of Swabian Bavaria. A detailed presentation of the optimization and co-simulation results is provided for the top-down and bottom-up approaches. At the end, the results and potential shortcomings of the presented method are discussed.

\subsection{Optimization Results}
\begin{figure}[!ht]
    \centering
    \includegraphics[width=0.47\textwidth]{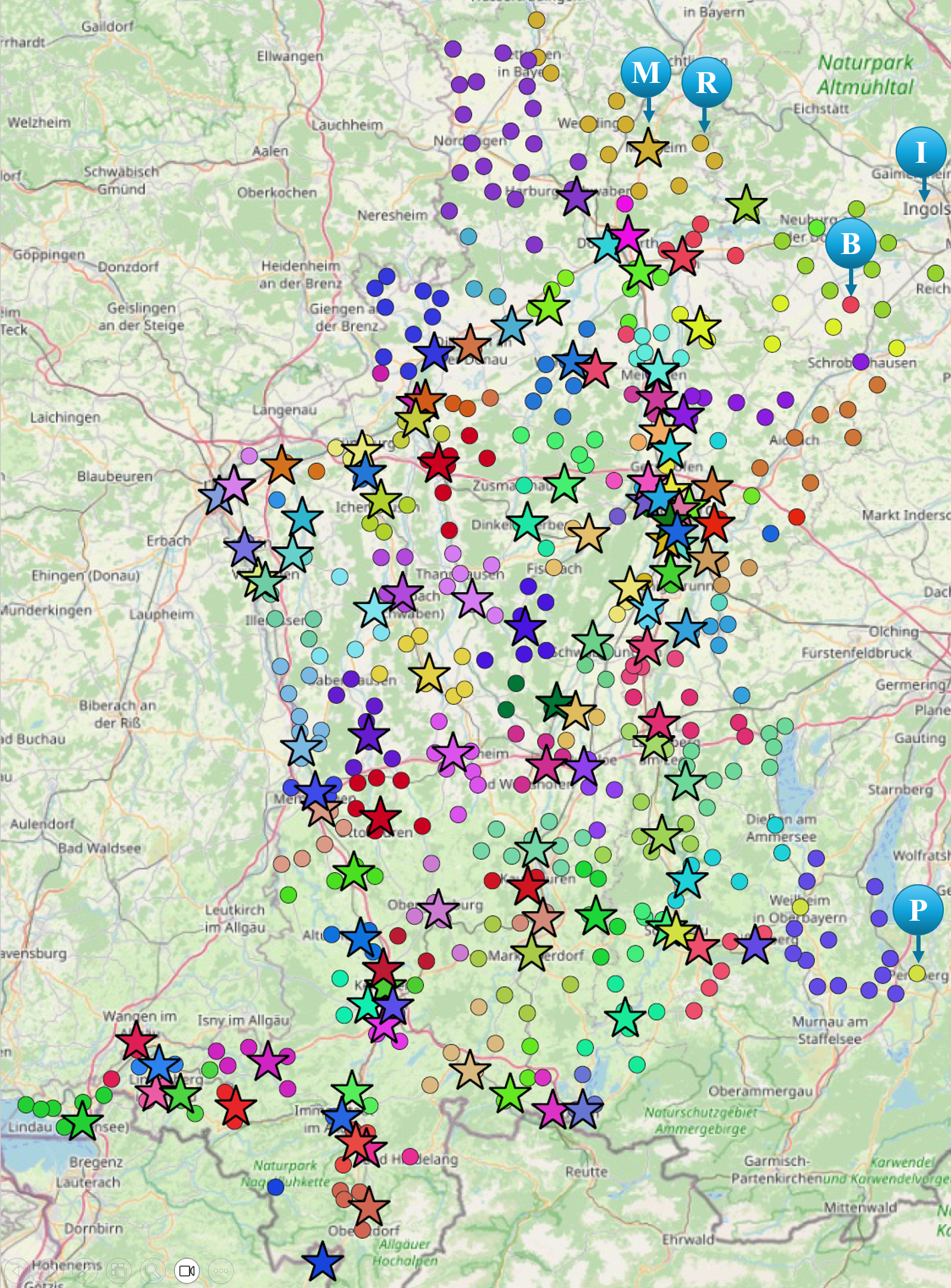}
    \vspace{1mm}
    \caption{Resulting assignment of municipalities (dots) to the 110kV-substations (stars) for the case study region according to the optimization in \ref{subsec:Disaggregation}. If a municipality is assigned to multiple substations, for this representation, the color is indicated by the substation with the highest load share.}
    \label{fig:lechwerke_optimization_results}
\end{figure}

The optimization results presented in \Cref{fig:lechwerke_optimization_results} show a reasonable geographical match between the 110~kV substations and the municipalities.
However, some municipalities are supplied from substations at unrealistic distances, such as Penzberg (see yellow dot at \circled{P} in \Cref{fig:lechwerke_optimization_results}) in the south-eastern part of the region or Berg im Gau (see red dot at \circled{B} in \Cref{fig:lechwerke_optimization_results}) in the north-eastern part.
These municipalities share two properties with each other and similar outliers.
These are in rural areas and at the edge of the geographical scope of the case study region. Possible substations that are closer to the municipalities can exist outside the geographical scope, but cannot be considered in the optimization.
This effect is amplified in rural regions, as they have a lower overall density of substations.
For example, the north-eastern part of the chosen region is approximately 25~km from the city of Ingolstadt (see \circled{I} in \Cref{fig:lechwerke_optimization_results}), which is just outside the region and has about 140,000 inhabitants.
Additional information about the neighboring region outside the chosen RoI could lead to a better matching of municipalities in rural areas at the edge of the RoI.
The next section demonstrates the validity of the introduced optimization, considering load flows in PowerFactory for each of the 8,760 simulated time steps.

\subsection{Results of the 110kV Grid}
\begin{figure}[!ht]
    \centering
    \includegraphics[width=0.442\textwidth]{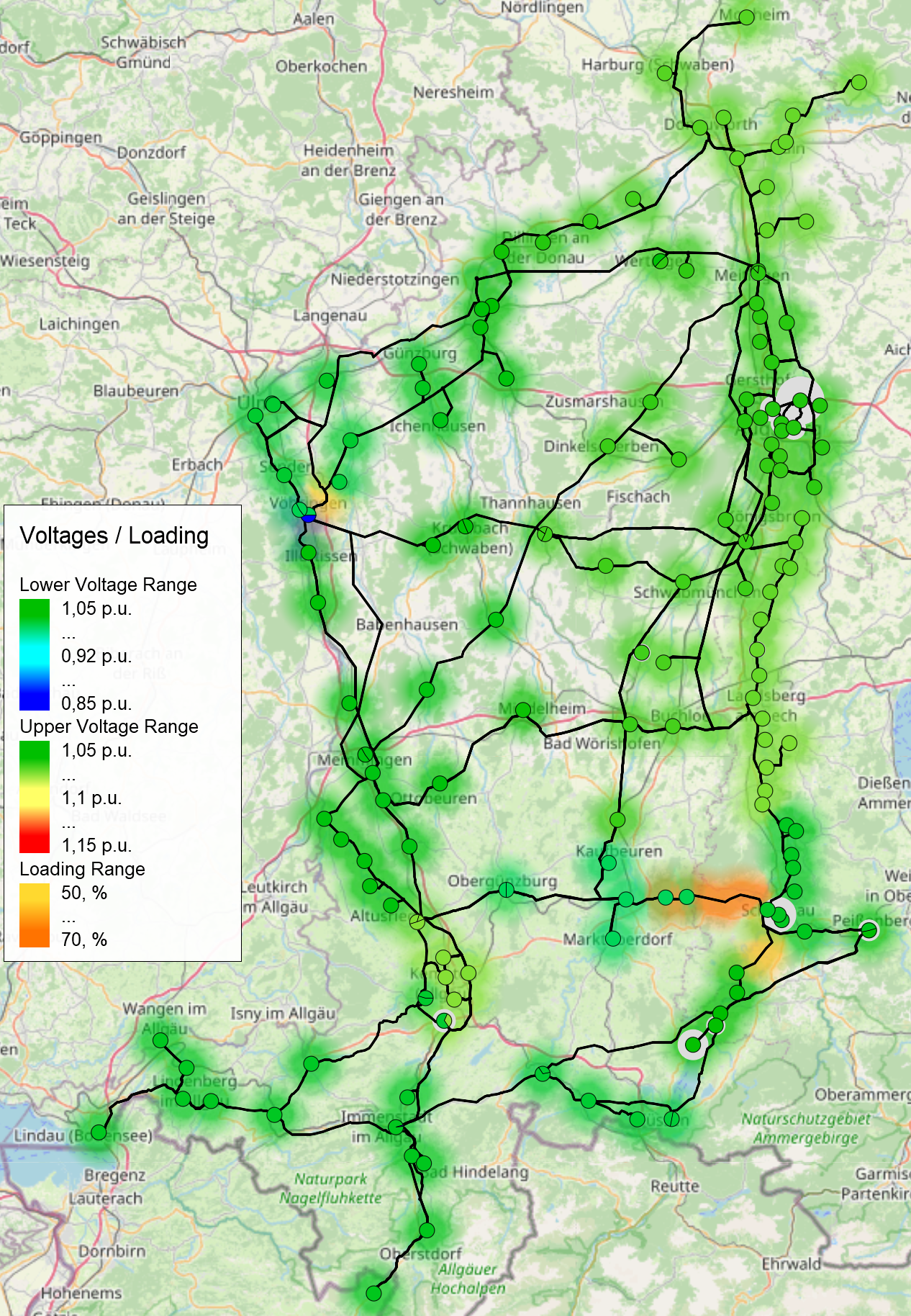}
    \caption{Snapshot of the 110~kV HV grid model for the peak load hour 4430 (4th of July 2 p.m.) in the simulated year 2025. The bus voltages are close to the desired value of 1 per unit (p.u.).}
    \label{fig:voltage_levels}
\end{figure}

\begin{figure} [htb!]
    \centering
    \includegraphics[width=0.45\textwidth]{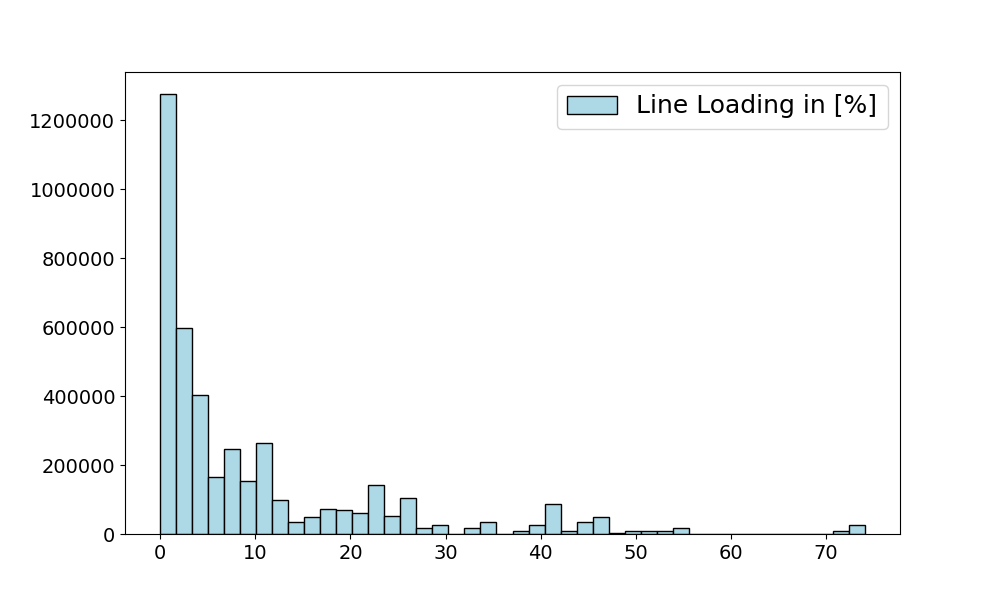}
    \caption{Histogram of the line loadings in percent according to their nominal line capacities for all lines connecting substations in the 110~kV electrical grid.}
    \label{fig:histogram_lines}
\end{figure}

\begin{figure} [htb!]
    \centering
    \includegraphics[width=0.45\textwidth]{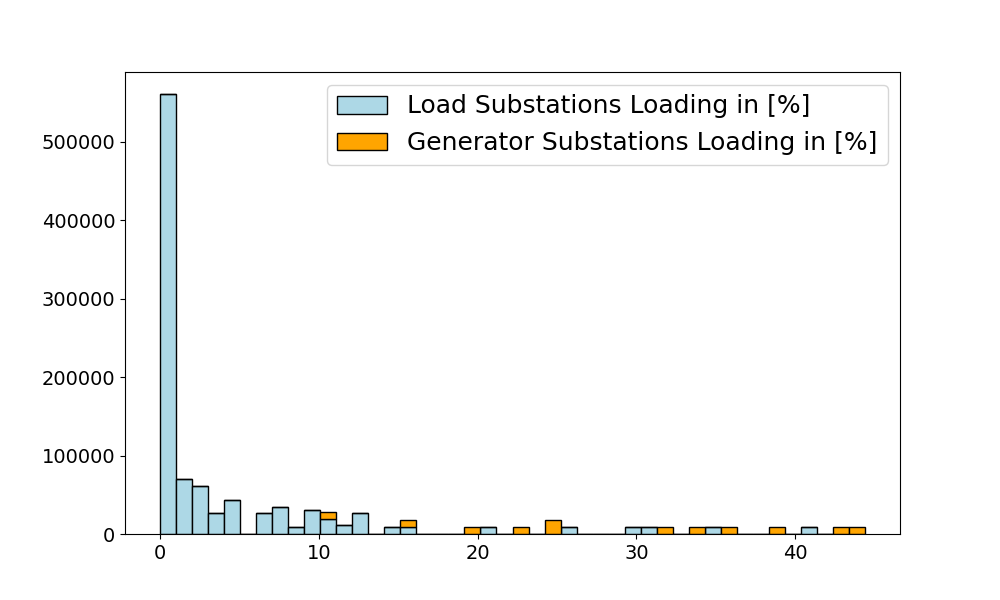}
    \caption{Histogram of the transformer loadings in the 110~kV electrical grid given in percent according to their nominal powers at the substations. Transformers for generation are indicated in orange, while transformers primarily for load distribution are in blue.}
    \label{fig:histogram_transformers}
\end{figure}

As exemplary seen in \Cref{fig:voltage_levels}, all the load flows are successfully converging, meaning from a stationary aspect the network is stable for the given year in hourly intervals.
In \Cref{fig:histogram_lines}, line utilization in the 110~kV network is shown. It shows that the lines are not overloaded with a minimum value 0\%, a temporary maximum value of 74.061\%, and a mean value of 9.958\% of the simulated 8,760 time steps.
The highest line loadings are located east to west between the substations located in Schongau and Bidingen in the southern part, which is indicated by the orange line in \Cref{fig:voltage_levels}
In this area, the interconnection of the substations is low and therefore fewer options for power transmission are available.
Additionally, in Schongau in the east side of the RoI, a hydropower plant is located, which is designed to transmit power to the west in Bidingen. The transmission lines in the south and north directions follow the river Lech, where multiple hydropower plants are situated in a line following the river path to supply the area in their vicinity. 
The transformer loadings in \Cref{fig:histogram_transformers} show that transformers for both types, load and generation, are not overloaded. 
The substations located at the hydropower plants in the region are more utilized with a minimum of 10.169\%, a maximum of 44.372\%, and a mean of 28.777\%, while the transformers with the load mapping by the optimization have a minimum of 0.0168\%, a maximum of 40.989\%, and a mean of 4.11\%.

\subsection{Simulation Results for Municipality Rögling}
According to the optimization results, the municipality Rögling is supplied by the substation in the municipality Monheim (see \circled{R} and \circled{M} in \Cref{fig:lechwerke_optimization_results}), which are at a distance of 9~km.

To accurately represent this sub-simulation in the main-simulation, some additional steps are necessary. 
The substation in Monheim supplies eleven other municipalities in addition to Rögling. 
These provide the statistical values from the top-down approach to the substation. 
Thus, the mean electrical power of Rögling provided by the BEA is subtracted at the substation, while the total load from the sub-simulation of Rögling is added.

\begin{figure} [htb!]
    \centering
    \includegraphics[width=0.45\textwidth]{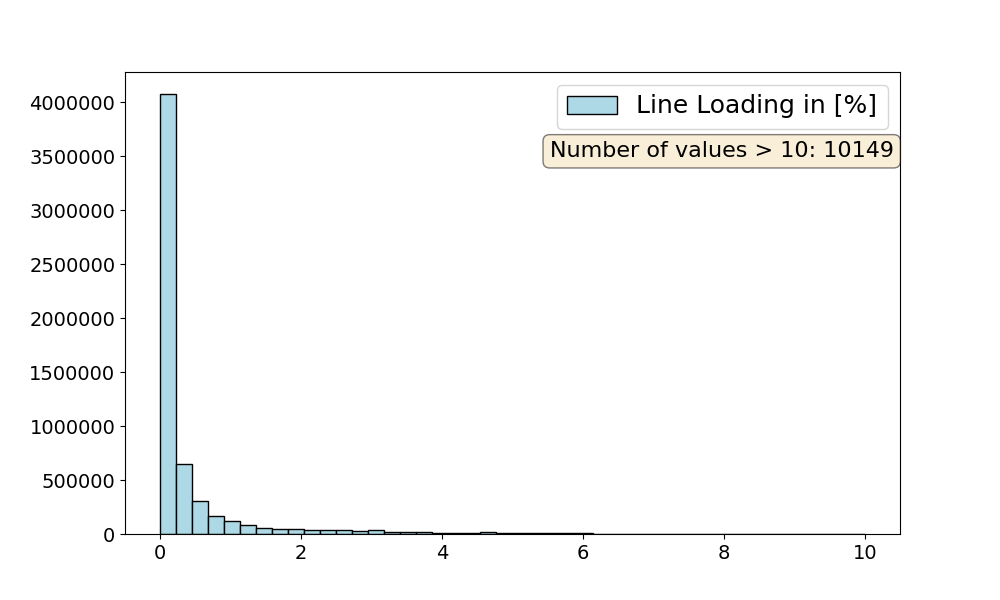}
    \caption{Line load percentage of all low voltage lines inside the generated network in Rögling.}
    \label{fig:histogram_lines_roegling}
\end{figure}

\begin{figure} [htb!]
    \centering
    \includegraphics[width=0.45\textwidth]{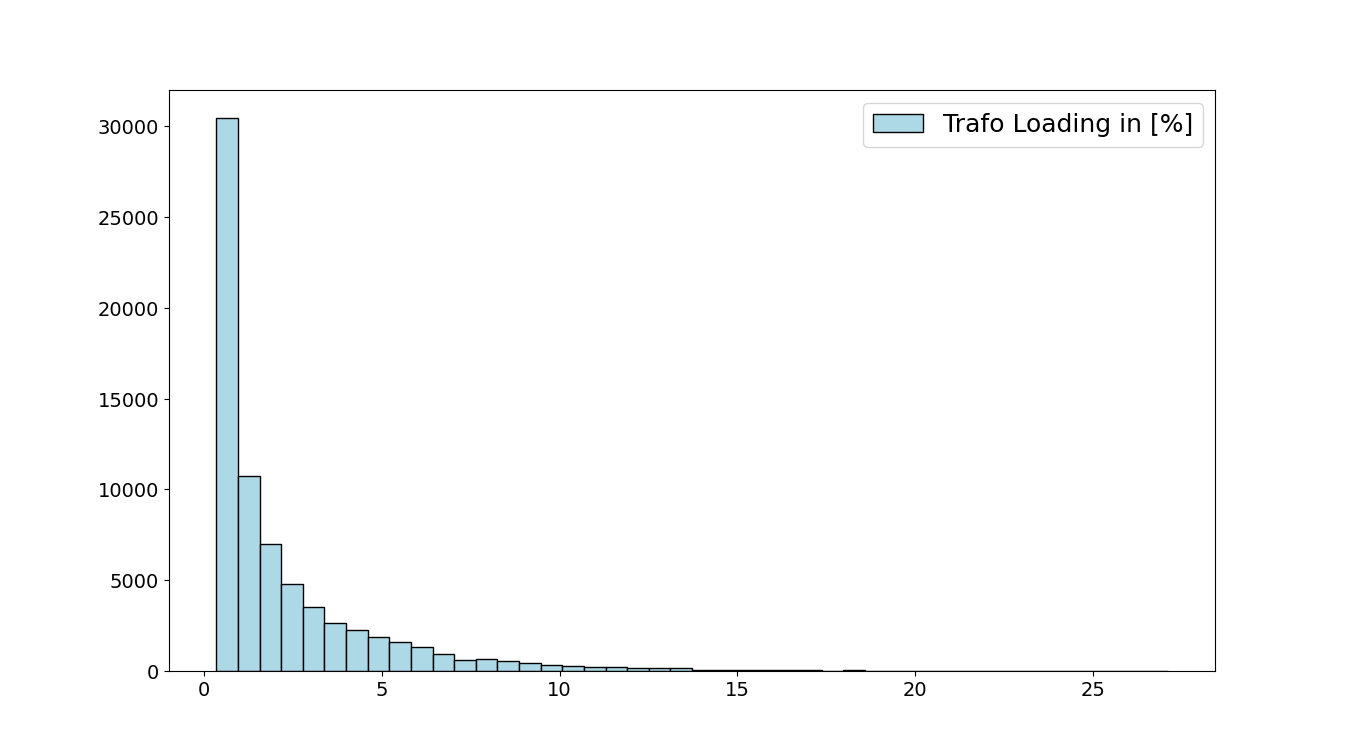}
    \caption{Transformer load percentage at the local substations inside the generated network in Rögling.}
    \label{fig:histogram_transformers_roegling}
\end{figure}

Similar to the top-down approach, the utilization of lines and transformers is evaluated, but this time for the generated local low-voltage network. 
The line utilization in \Cref{fig:histogram_lines_roegling} is overall low with a minimum of 0\%, a maximum of 39.725\%, and a mean of 0.457\%.
In \Cref{fig:histogram_transformers_roegling}, the transformer utilization is also low with a minimum of 0.337\%, a maximum of 26.428\%, and a mean of 2.304\%. 

Because there is no ground truth for these kinds of evaluations, further iterative work is needed to approach realistic results. 
For example, the models built using the top-down approach can be further enhanced by a better-tuned coupling between the generated LV network and the type of MES building models inserted into it. 

\subsection{Comparison of Approaches to Reference Value}
Due to the relatively small size of the chosen municipality, Rögling, in comparison to the HV network in the region, the comparison is limited to the FEC of Rögling and the load at the designated substation Monheim between the static top-down value and the dynamic bottom-up value. 

The FEC in Rögling, according to the top-down optimization, is 1763.711~MWh/a while the FEC from the bottom-up model of Rögling is 1001.081~MWh/a.
When comparing these values to the reference value of Rögling from the BEA of 1196~MWh/a, the FEC of the bottom-up dynamic model is 19.47\% lower than the reference, and the top-down optimization FEC value is 47.4\% higher than the reference.
This means that for the municipality of Rögling, the bottom-up approach produces a more accurate FEC to the reference value in addition to the possibility of analysis in a LV Grid.
This suggests that highly detailed, dynamic local MES models of municipalities provide a more reliable approach for calculating realistic electrical power consumption.


\section{Conclusion and Outlook}
\label{sec:Conclusion and Outlook}
We present a novel solution for coupling models at different resolutions and formats across various software and domains, thereby bridging the data and model granularity gap for power grids analysis.
We introduce an optimization-based method to adjust for inconsistencies in incorporating data from external sources.
The novel hybrid co-simulation framework design enables the interweaving of static load time series from \textit{top-down approaches} with dynamic model simulations for local analyses in an arbitrary Region of Interest using \textit{bottom-up approaches}. 
With the advanced modular co-simulation approach, we contribute to solving the granularity gap problem for data with different temporal and spatial resolutions, models with arbitrary formats and software dependencies, as well as various simulation techniques.
The applicability of the framework is demonstrated with an exemplary region in Germany.

Future research questions include the parallelization of \textit{bottom-up approaches} using high-performance computing to enable the simultaneous replacement of multiple substations, thereby analyzing the direct impact on the high-voltage model.
This approach allows for large-scale analyses with highly detailed, dynamic local MES models, which can be integrated with top-down approaches. 

\section*{Acknowledgments}
This work was conducted within the framework of the Helmholtz Program Energy System Design (ESD 37.12.02) and is partially funded under the project “Helmholtz platform for the design of robust energy systems and their supply chains” (RESUR).

\bibliographystyle{IEEEtran}
\bibliography{References}

\end{document}

%% file: tex/macros.tex
\usepackage[cmex10]{amsmath}
\ifCLASSINFOpdf
   \usepackage[pdftex]{graphicx}
\else
   \usepackage[dvips]{graphicx}
\fi
\usepackage[hidelinks]{hyperref}
\usepackage{cleveref} 
\usepackage[dvipsnames]{xcolor} 
\usepackage{listings} 
\usepackage{xspace}
\usepackage{multirow}
\usepackage{booktabs}

\usepackage[font=footnotesize]{caption}
\usepackage[font=footnotesize]{subcaption}
\usepackage{glossaries}
\usepackage{amsfonts}
\usepackage{enumitem}
\usepackage[false]{anonymous-acm}

\usepackage{algorithm,algorithmic}

\usepackage{titlesec}
\titlespacing*{\section}{0pt}{*0.8}{*0.8}
\titlespacing{\subsection}{0pt}{*0.8}{*0.8}
\renewcommand{\thesubsubsection}{\arabic{subsubsection}}
\titleformat{\subsubsection}[runin]{\itshape}{\thesubsubsection)}{0.5em}{}
\titlespacing*{\subsubsection}{\parindent}{0pt}{*0.8}

\makeatletter
\def\thmhead@plain#1#2#3{%
  \thmname{#1}\thmnumber{\@ifnotempty{#1}{ }\@upn{#2}}%
  \thmnote{ {\the\thm@notefont#3}}}
\def\thm@space@setup{\thm@preskip=2pt
\thm@postskip=8pt}
\let\thmhead\thmhead@plain
\makeatother
\setkeys{glslink}{hyper=false}
\usepackage{theorem}

\newacronym{opf}{OPF}{Optimal Power Flow}
\newacronym{pf}{PF}{Power Flow}
\newacronym{qp}{QP}{quadratic program}
\newacronym{nlp}{NLP}{nonlinear programming}
\newacronym{rapidpf}{rapid\textsc{pf}}{rapid prototyping for distributed Power Flow}
\newacronym{admm}{\textsc{admm}}{Alternating Direction Method of Multipliers}
\newacronym{aladin}{\textsc{aladin}}{Augmented Lagrangian based Alternating Direction Inexact Newton method}
\newacronym{ocd}{\textsc{ocd}}{Optimality Condition Decomposition}
\newacronym{app}{\textsc{app}}{Auxiliary Problem Principle}
\newacronym{sqp}{\textsc{sqp}}{Sequential Quadratic Programming}
\newacronym{kahip}{KaHIP}{Karlsruhe High Quality Partitioning}
\newacronym{kaffpa}{KaFFPa}{Karlsruhe Fast Flow Partitioner}
\newacronym{ders}{DERs}{distributed energy resources}
\newacronym{itd}{ITD}{integrated transmission and distribution systems}
\newacronym{dsos}{DSOs}{distribution system operators}
\newacronym{dso}{DSO}{distribution system operator}
\newacronym{tsos}{TSOs}{transmission system operators}
\newacronym{tso}{TSO}{transmission system operator}
\newacronym{mpc}{MPC}{model predictive control}
\newacronym{pv}{PV}{photovoltaic}
\newacronym{ev}{EV}{electric vehicle}
\newacronym{ess}{ESS}{distributed energy storage system}
\newacronym{tcl}{TCL}{thermostatically controlled load}
\newacronym{soc}{SOC}{second-order correction}
\newacronym{ecosim}{eCoSim}{\textit{e}nergy system \textit{Co-Sim}ulation}
\newacronym{easimov}{eASiMOV}{\textit{e}nergy system \textit{A}nalysis, \textit{Si}mulation, \textit{M}odelling, \textit{O}ptimization and \textit{V}isualization}
\newacronym{matpower}{\textsc{matpower}}{Free, open-source tools for electric power system simulation and optimization }
\newacronym{LDB}{LDB}{Logical Delay Block}
\newacronym{VPN}{VPN}{virtual private network}

